\documentclass[10pt,conference,letterpaper]{IEEEtran}

\usepackage{graphicx}
\usepackage{xcolor}
\usepackage{url}
\newcommand{\flowbibchange}[1]{#1}
\newcommand{\rev}[1]{#1}
\newcommand{\FlowStencilMaxAutoSpeedup}{12.98}
\newcommand{\FlowStencilGeoMeanBestSpeedup}{{2.29}}
\newcommand{\FlowStencilMaxBestSpeedup}{4.29}
\usepackage{booktabs}
\usepackage{cite}
\usepackage[linesnumbered,ruled,vlined]{algorithm2e}

\usepackage{microtype}
\begin{document}

\title{FlowStencil: Accelerating Stencil Computation on Arm SME via Lifetime-Aware Accumulation}
\author{Hualun Zhu, Hang Cao, Chenyang Huang, Qinghua Yu, Yi He}
\maketitle

\begin{abstract}Stencil computation is a common iterative regular-grid pattern in scientific
    simulation and general-purpose parallel computing, with applications ranging
    from bioinformatics and climate modeling to image processing.
    Modern processors use vector and matrix units to expose parallelism in stencil
    kernels. However, existing matrix-based mappings generally do not support
    matrix execution for one-dimensional stencils, while matrix-register
    utilization depends strongly on the stencil shape.
    \rev{For every fixed output block, these mappings pay startup and
    retirement costs on top of boundary handling, which together can limit
    overall performance.}
    This paper proposes FlowStencil, a novel \rev{matrix-unit execution method for
    stencils on} Arm Scalable Matrix Extension (SME).
    FlowStencil organizes stencil execution around output lifetimes through a
    rolling-accumulation scheme.
    Within this scheme, it reconstructs the spatial layout to match SME
    outer-product computation, thereby reducing data reorganization overhead.
    Also, algebraic temporal fusion is integrated into rolling execution to
    reduce intermediate-grid loads and stores.
    Furthermore, FlowStencil extends the utilization of matrix units to one-dimensional stencils, which few approaches have explored.
    On the evaluated Arm SME platform, FlowStencil achieves speedups of up to
    $\FlowStencilMaxAutoSpeedup\times$ over an auto-vectorized
    implementation and $\FlowStencilGeoMeanBestSpeedup\times$ on
    average over state-of-the-art stencil \rev{methods}.
\end{abstract}

\section{Introduction}
\label{sec:intro}

Stencil computation is a fundamental pattern in scientific computing and a
representative workload of the structured-grid motif in the Berkeley
report~\cite{Asanovic+:eecstr06berkeleyview}.
A stencil updates each point of a regular grid from a fixed pattern of
neighbor points, and the update is repeated over many time steps.
Stencils are the main kernels of finite-difference solvers for partial
differential equations, which underlie applications such as weather and
seismic simulation~\cite{Zhang+:ics23ebisu}.
Within a time step, each input point is read by several neighbors; across
time steps, each step depends on the complete result of the previous one.
Since a stencil performs few arithmetic operations per loaded value, its
performance is set mainly by data movement, which in turn depends on how
the computation is organized in space and
time~\cite{Datta+:sc08,Yuan+:sc21tv}.
Vector units have long been the main source of in-core parallelism for this
pattern, and stencil-specific vectorization has been studied
extensively~\cite{Henretty+:ics13,Yuan+:sc21tv,Zhang+:ppopp25jigsaw}.
Matrix units open a different design space.
Compiler auto-vectorization targets vector registers and does not map a
stencil to the matrix accumulators of the Arm Scalable Matrix Extension
(SME).

SME provides a two-dimensional accumulator array, ZA, and outer-product
instructions that combine two vectors and accumulate the product into a
tile of ZA.
A single outer product thus updates a two-dimensional block of outputs.
A stencil, in contrast, gathers each output from a sparse neighborhood that
spans several directions, and star-shaped stencils leave many entries of a
dense coefficient block empty~\cite{Huang+:sc25hstencil}.
The input operands of a stencil therefore do not arrive in the layout that
an outer product consumes.
To turn matrix throughput into stencil throughput, an implementation has to
reorganize inputs into outer-product operands while keeping the matrix
tiles occupied.
It also has to decide when each accumulated output is complete and can
leave ZA.
These costs interact and form a single execution problem, so high peak
throughput of the matrix unit does not translate directly into stencil
throughput.

Recent work has established how stencils can use SME.
STOP~\cite{Zhao+:ics24vopstencil} rewrites the stencil in scatter form and
maps 2D and 3D stencils to outer products on a fixed output block.
HStencil~\cite{Huang+:sc25hstencil} combines outer products with vector
multiply-accumulate (MLA) instructions and tunes this block kernel for
matrix utilization.
SMEStencil~\cite{Wang+:tpds26smestencil} composes 1D axis sub-operators on
SME into high-order 3D stencils.
Each of them organizes execution around a fixed output block or an axis
sub-operator, and leaves open when an output can leave ZA and how
execution continues across time steps.
Standalone 1D stencils also remain outside these mappings, since STOP
excludes 1D grids and the 1D operators of SMEStencil are axis components
of 3D stencils.

Time stepping adds a second dimension to this problem.
Temporal blocking and time skewing reuse data across time steps and reduce
the traffic of intermediate grids~\cite{Wonnacott:ijpp02,Bondhugula+:pldi08,Yuan+:sc17}.
Temporal Vectorization~\cite{Yuan+:sc21tv} and
Jigsaw~\cite{Zhang+:ppopp25jigsaw} go further and group points of different
time steps into the same vector, which shows that time can be a dimension
of register organization.
These studies also show that the benefit of temporal locality is bounded by
how far dependences allow steps to overlap and how much intermediate state
fits on chip~\cite{Zhang+:ics23ebisu,Yuan+:sc21tv,Zhang+:ppopp25jigsaw}.
On SME, ZA is the on-chip state closest to the outer products, and it also
holds outputs that are still incomplete, so each restart of a fixed output
block adds startup and retirement costs.
The way time steps are organized therefore determines both how long an
output stays in ZA and how its operands are laid out.
The question is how to write an output out of ZA as soon as it is complete,
let the freed accumulator space take over the following outputs without
restarting a block, and give the next outer product its operands in the
layout it consumes, both within a time step and across time steps.

This paper presents FlowStencil,
which organizes stencil execution on SME around output lifetimes.
Under rolling accumulation, an output occupies accumulator space in ZA from
its first contribution, collects the contributions of successive outer
products, and is written out once its neighborhood is complete.
The released accumulator space then takes over the following outputs, so
execution advances continuously along the grid instead of restarting a
fixed output block.
FlowStencil builds two design axes on this organization.
On the spatial axis, an outer-product-aligned layout arranges the grid so
that loaded data serves directly as outer-product operands.
On the temporal axis, time stepping proceeds within rolling accumulation, so
that intermediate states are consumed from ZA and the cache, which reduces
intermediate-grid loads and stores.
The 1D, 2D, and 3D instantiations of FlowStencil share this organization and differ
in the form each axis takes.
The 2D instantiation combines a phase layout with algebraic temporal fusion,
which composes several time steps into one larger stencil.
The 1D instantiation also relies on algebraic temporal fusion.
The 3D instantiation uses a temporal pipeline, which evaluates the original
stencil at each stage and keeps intermediate time levels in cache.
With these instantiations, FlowStencil is the first approach that systematically
implements and evaluates matrix execution for standalone 1D stencils on
SME.
\begin{figure}[t]
  \centering
  \includegraphics[width=\columnwidth]{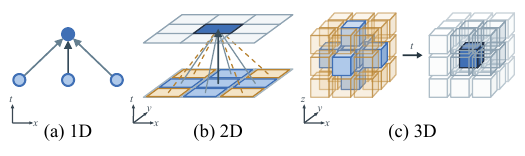}
  \caption{Radius-1 stencil patterns. (a) 1D. (b) 2D. (c) 3D.
    Blue points form the star pattern; amber points are the extra points of
    the box pattern; arrows go from step $t$ to step $t+1$.}
  \label{fig:bg-stencil-shapes}
\end{figure}

This paper makes the following contributions:
\begin{itemize}
  \item We propose FlowStencil, a rolling-accumulation scheme that organizes stencil
        execution on SME around output lifetimes and continuously recycles
        accumulator space as the computation advances along the grid.
  \item Within this organization, we design an outer-product-aligned layout
        and embed time stepping into rolling accumulation through \rev{algebraic
          fusion along with} a temporal pipeline.
        Together they reduce data reorganization and intermediate-grid loads and
        stores, and extend matrix execution to standalone 1D stencils.
  \item FlowStencil instantiates different forms from 1D to 3D and is evaluated on an
        Arm SME platform against state-of-the-art stencil implementations across
        stencils of different shapes and orders, demonstrating its effectiveness.
\end{itemize}

\section{Background}
\label{sec:background}

\subsection{Stencil Workloads and Arm SME}
\label{sec:bg-stencil-sme}

A stencil computation iterates over a regular $d$-dimensional grid.
At each time step $t$, every interior point $u_{\mathbf{i}}$ receives a
weighted sum of its neighbors in a fixed pattern $\mathcal{N}$ of signed
offsets,
\begin{equation}
  u^{t+1}_{\mathbf{i}} = \sum_{\mathbf{o}\in\mathcal{N}} w_{\mathbf{o}}\,
  u^{t}_{\mathbf{i}+\mathbf{o}},
  \label{eq:stencil}
\end{equation}
where each coordinate of an offset $\mathbf{o}$ ranges over
$-r,\dots,r$ for a stencil of radius $r$.
Box and star stencils use the patterns
\begin{equation}
  \mathcal{N}_{\mathrm{box}} = \{\mathbf{o} : \|\mathbf{o}\|_\infty\le r\},
  \quad
  \mathcal{N}_{\mathrm{star}} = \{\mathbf{o}\in\mathcal{N}_{\mathrm{box}} :
  \|\mathbf{o}\|_0\le1\},
  \label{eq:star-box}
\end{equation}
where $\|\mathbf{o}\|_0$ counts the nonzero coordinates of $\mathbf{o}$.
A radius-$r$ box stencil in $d$ dimensions thus has $(2r+1)^d$ points, and a
star stencil keeps only the $2dr+1$ points on the coordinate axes.
The 2D five-point and nine-point stencils are the radius-1 star and box
cases, and the 3D seven-point and 27-point stencils are their 3D
counterparts (Fig.~\ref{fig:bg-stencil-shapes}).
The update in Eq.~(\ref{eq:stencil}) is of the Jacobi type: every output of
step $t+1$ reads only values of step $t$, so the outputs of one step are
independent, and two buffers holding consecutive time levels suffice.
Points on the physical boundary keep fixed values at every step.

\begin{figure}[t]
  \centering
  \includegraphics[width=\columnwidth]{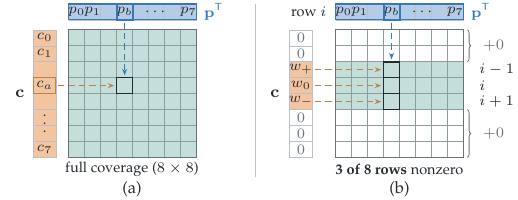}
  \caption{Outer-product computation on SME.
    (a) An FP64 outer product updates one $8\times8$ tile.
    (b) Scatter view at horizontal offset $s=0$ for a radius-1 2D stencil.
    White cells of $\mathbf{c}$ are zero coefficients; white output cells
    receive zero contribution in this update.}
  \label{fig:bg-outer-product}
\end{figure}

Arm extends its vector instruction set with the Scalable Vector Extension
(SVE), whose vector length is chosen by the implementation in multiples of
128 bits, and code written once runs on any supported length through
predication~\cite{Stephens+:micro17sve}.
The Scalable Matrix Extension (SME) builds on SVE with a streaming execution
mode and a two-dimensional accumulator array, ZA, of
$\mathrm{SVL}/8 \times \mathrm{SVL}/8$ bytes, where SVL is the streaming
vector length~\cite{Wilkinson+:pmbs22sme}.
ZA is divided into tiles by element size.
With 512-bit vectors, a vector holds eight FP64 elements, and ZA provides
eight FP64 tiles of $8\times8$ elements each.
The instruction central to stencils accumulates an outer product into a
tile; the others move vectors into or out of tile rows and columns and clear
a tile~\cite{Remke+:scw24hellosme,Arm:ddi0616sme}.
The FP64 outer-product instruction FMOPA takes a column vector $\mathbf{c}$
and a row vector $\mathbf{p}$ and updates tile $k$ as
\begin{equation}
  \setlength{\arraycolsep}{2pt}
  \mathrm{ZA}_k \mathrel{+}=
  \left(\begin{array}{c} c_0\\ \vdots\\ c_7 \end{array}\right)
  \left(\begin{array}{ccc} p_0 & \cdots & p_7 \end{array}\right)
  =
  \left(\begin{array}{ccc}
      c_0p_0 & \cdots & c_0p_7 \\
      \vdots & \ddots & \vdots \\
      c_7p_0 & \cdots & c_7p_7
    \end{array}\right),
  \label{eq:fmopa}
\end{equation}
so one instruction performs 64 multiply-accumulate operations, whereas a
vector multiply-accumulate on the same vectors performs eight.
As Fig.~\ref{fig:bg-outer-product}(a) shows, element $c_a$ of the column
vector and element $p_b$ of the row vector meet at cell $(a,b)$ of the
tile, so every cell receives one product.
A tile keeps its partial sums across instructions, which lets many outer
products accumulate into the same block of outputs before the block is read
out.

\subsection{\protect\rev{Outer-Product Mapping Challenge}}
\label{sec:bg-mapping}

Equation~(\ref{eq:stencil}) reads as a gather: each output collects its
neighbors.
The same computation can be read as a scatter, in which each input
contributes to every output that depends on it~\cite{Zhao+:ics24vopstencil}.
For a 2D stencil with output $u_{m,q}$ in row $m$ and column $q$, input
$u^{t}_{i,j}$ adds $w_{i-m,\,j-q}\,u^{t}_{i,j}$ to every output
$u^{t+1}_{m,q}$ within the radius,
\begin{equation}
  \setlength{\arraycolsep}{2pt}
  \left(\begin{array}{ccc}
      u^{t+1}_{i-r,j-r} & \cdots & u^{t+1}_{i-r,j+r} \\
      \vdots            &        & \vdots            \\
      u^{t+1}_{i+r,j-r} & \cdots & u^{t+1}_{i+r,j+r}
    \end{array}\right)
  \mathrel{+}=
  \left(\begin{array}{ccc}
      w_{r,r}  & \cdots & w_{r,-r}  \\
      \vdots   &        & \vdots    \\
      w_{-r,r} & \cdots & w_{-r,-r}
    \end{array}\right)
  u^{t}_{i,j},
  \label{eq:scatter}
\end{equation}
where $w$ is zero outside the pattern.
The coefficient matrix is the gather pattern reversed in both
directions~\cite{Zhao+:ics24vopstencil}.
Fix one input row $i$ and one column offset $s=j-q$.
Taking eight inputs $p_b=u^{t}_{i,\,q_b+s}$ for eight output columns $q_b$,
and the coefficients $c_a=w_{i-m_a,\,s}$ for eight output rows $m_a$, the
contributions of this row and offset to an $8\times8$ output block are
exactly the outer product of Eq.~(\ref{eq:fmopa}).
Fig.~\ref{fig:bg-outer-product}(b) shows the radius-1 case, in which only
the three entries of $\mathbf{c}$ for output rows $i-1$ through
$i+1$ are nonzero.
The illustrated offset is $s=0$, and the figure abbreviates the corresponding
coefficients $w_{+1,0}$, $w_{0,0}$, and $w_{-1,0}$ as $w_+$, $w_0$, and $w_-$.
A full update repeats this for every input row in range and every column
offset of the pattern.

The scatter form maps a stencil to outer products, but the stencil data do
not fill them.
First, for one input row, only the $2r+1$ output rows within the radius
receive nonzero coefficients, so the remaining rows of $\mathbf{c}$ are zero
and their part of the instruction does no useful work.
A star stencil further concentrates its weights on the axes, so the column
offsets other than zero touch a single output row and leave most of
$\mathbf{c}$ at zero~\cite{Huang+:sc25hstencil}.
Second, the operand $\mathbf{p}$ for each column offset must contain inputs
shifted by $s$ relative to the output columns.
The grid is stored by rows in its natural order, so these shifted vectors
are assembled from unaligned loads or from register permutations that
combine adjacent vectors, and each offset needs its own vector.
Third, an output block is complete only after every input row in its
range has contributed, so its partial sums occupy a tile throughout the
scan of those rows.
Writing the block back then requires reading the tile rows or columns into
vectors and storing them.
Finally, any layout other than the natural one must be produced from the
input grid and converted back for the output.

Mapping a stencil to SME therefore adds costs on both sides of the outer
products.
On the input side, operand vectors must be assembled in the layout that the
outer products read.
On the output side, partial sums stay in ZA until every contribution has
arrived and are then written back in the natural grid layout.
These costs depend on the shape and radius of the stencil, and they
recur at every time step unless the execution carries values across steps.

\subsection{Existing SME Mappings and Gap}
\label{sec:bg-gap}

Existing SME stencil mappings organize these costs around a fixed unit of
work.
STOP derives coefficient lines from the scatter form and covers the
pattern with a subset of them.
Each fixed output block is then computed with outer products, using
register blocking and an instruction order that reuse input
and coefficient vectors~\cite{Zhao+:ics24vopstencil}.
HStencil computes the scatter part of a stencil with outer products and the
gather part with vector multiply-accumulate, and accumulates the vector
results into ZA in place.
It also interleaves matrix instructions with vector and memory
instructions and prefetches block inputs when the working set exceeds the
cache~\cite{Huang+:sc25hstencil}.
SMEStencil maps the 1D sub-operator along each axis to SME and composes
these sub-operators into high-order 3D stencils, with memory-level
optimizations in the kernel and multicore execution in the
application~\cite{Wang+:tpds26smestencil}.

These mappings optimize different levels of the problem, yet all three
advance one time step per sweep over a fixed output block or an
axis sub-operator: each block accumulates over the input rows in its
range and is written back before the next block reuses its tile.
None of them organizes the computation around when an output can leave ZA
or how the next outer product obtains its operands.
They also do not carry such an organization across time steps within a
single execution framework.
Standalone 1D stencils also remain largely outside these mappings, since
STOP excludes 1D grids and the 1D operators of SMEStencil are axis
components of 3D stencils.
The next section builds such a framework.

\section{FlowStencil}
\label{sec:flow}

\subsection{Motivation}
\label{sec:flow-motivation}

\begin{figure*}[!t]
  \centering
  \includegraphics[width=\textwidth]{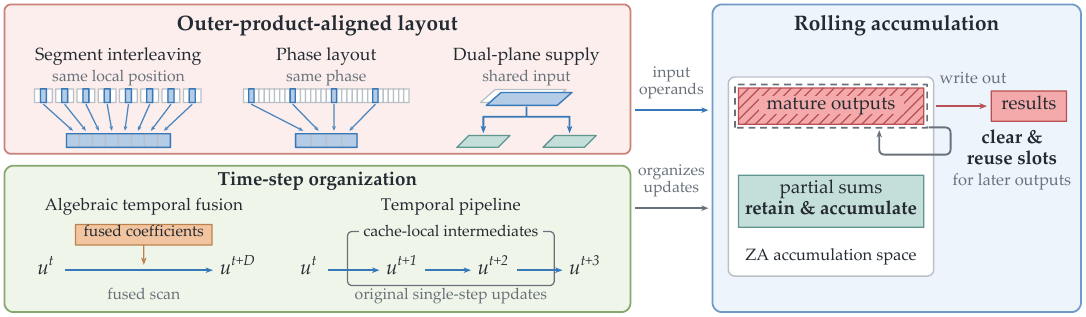}
  \caption{Overview of FlowStencil. The outer-product-aligned layout supplies the
    updates of rolling accumulation in ZA, and time stepping proceeds within
    rolling accumulation as algebraic temporal fusion or a temporal
    pipeline with cache-local intermediate results.}
  \label{fig:flow-overview}
\end{figure*}

The existing approaches presented in the previous chapter compute a stencil one fixed
output block at a time.
A block clears its tiles and reads the inputs above the block until
its first output row is complete.
It then accumulates the contributions of every input row in its range and
writes the block back, after which the tiles are released.
The next block starts from empty tiles and reads the input rows near the
shared edge again, so every block pays a startup phase and a retirement phase, plus a
new round of operand assembly.
With a radius-$r$ stencil, each block of $H$ output rows reads $H+2r$ input
rows, and the overlap grows with the radius.

And time stepping makes this cost structure harder to avoid.
Temporal blocking and time skewing reuse data across time steps and reduce
the volume of intermediate grids~\cite{Wonnacott:ijpp02,Bondhugula+:pldi08,Yuan+:sc17}.
Temporal Vectorization and Jigsaw organize points of different time steps
inside vector registers, which shows that time can serve as a dimension of
register organization~\cite{Yuan+:sc21tv,Zhang+:ppopp25jigsaw}.
Their benefit depends on the on-chip capacity that holds the
intermediate values and on the dependence boundary that each additional time
step widens.
They also depend on the data reorganization needed to keep the vectors
aligned.
On SME, the state that would carry such reuse is ZA itself, and ZA already
holds the outputs that are still incomplete.
The effective radius of a fused update grows with its depth, so a deeper
fusion lengthens the startup and retirement phases of every fixed block.
As a result, output lifetimes compete with operand supply and time
stepping for the same accumulator and cache capacity.

FlowStencil resolves this competition by organizing execution around output
lifetimes, as Fig.~\ref{fig:flow-overview} outlines.
At its core, \emph{rolling accumulation} keeps an output in ZA only while
it still receives contributions, so ZA holds the live outputs of a scan
instead of fixed blocks.
Two design axes build on this core and serve the other two demands on the
same capacity.
For operand supply, an \emph{outer-product-aligned layout} arranges grid
data so that loaded vectors serve directly as outer-product operands.
The second axis, \emph{time stepping within rolling accumulation},
advances several steps without writing every intermediate grid back to
memory.
In 1D and 2D it takes the form of \emph{algebraic temporal fusion}, which
composes $D$ steps into one update of radius $rD$ that the rolling slots
accumulate directly.
In 3D it takes the form of a \emph{temporal pipeline}, which evaluates the
original stencil at each stage and passes intermediate time levels through
cache-resident buffers.

\subsection{Rolling Accumulation}
\label{sec:flow-rolling}

Rolling accumulation scans the grid in one direction and follows each
output from its first contribution to its write-back.
The scanned update has effective radius $R$, which is $R=r$ for a single
step and $R=rD$ for an update that fuses $D$ steps.
In a 1D stencil, for example, the output at position $m$ depends on inputs
$m-R$ through $m+R$.
It enters ZA when the scan reaches $x=m-R$ and keeps its partial sum in an
accumulator slot while the next $2R$ inputs arrive.
At $x=m+R$ the output has received its last contribution and is mature,
so the output that matures at scan position $x$ is the one at $x-R$.
Once the mature value is written out, its slot can take over a later
output, so the scan advances across the grid without restarting blocks.
At most $2R+1$ outputs are live at any scan position, independently of the
grid extent.
For example, with $R=1$, input $x$ completes output $x-1$, updates
output $x$, and starts output $x+1$. The scan can thus retire $x-1$ without
restarting the other two sums.

In 2D, the scan advances over the input rows of a strip, and the outputs
mature as whole rows.
Algorithm~\ref{alg:flow-rolling} gives this schedule for one 64-column
strip of $H$ output rows.
A fixed-block schedule clears the tiles for every block of eight output
rows and reads its $8+2R$ input rows, so the $2R$ rows near each block edge
are read twice.
Algorithm~\ref{alg:flow-rolling} instead reads each input row once
(lines~\ref{ln:flow-load}--\ref{ln:flow-splice-r}) and retires one mature
row per input row (lines~\ref{ln:flow-mature}--\ref{ln:flow-zero}).
Output row $m$ occupies slot $m \bmod 8$ in all eight tiles, and each tile
holds eight of the 64 strip columns, so one slot across the tiles holds a
complete row.
The coefficient table is arranged by slot.
Entry $K[\rho][s]$ places the weight $C(d,s)$ of the scanned update, which
is $w_{d,s}$ of Eq.~(\ref{eq:scatter}) for a single step, in slot
$(\rho-d)\bmod 8$ for $|d|\le R$ and zero elsewhere.
The vector loaded at line~\ref{ln:flow-coef} thus gives every live row $m$
its weight $C(i-m,s)$, and one FMOPA updates all live outputs of a tile.
The slot zeroed at line~\ref{ln:flow-zero} is next used by row $i-R+8$,
whose first contribution arrives with input row $i-2R+8$, so the slot is
free in time whenever $2R+1\le 8$.

\begin{algorithm}[!t]
  $Z_0,\dots,Z_7\gets 0$\;
  \For{$i \gets -R$ \KwTo $H-1+R$}{
  \tcp{phase vectors of row $i$}
  \For{$\phi \gets 0$ \KwTo $7$}{
    $p_\phi\gets$Load($U^{(i)}_\phi$)\nllabel{ln:flow-load}\;
  }
  \For{$\phi \gets -R$ \KwTo $-1$}{
  $p_\phi\gets$Splice($U^{\leftarrow(i)}_{\phi+8},\,p_{\phi+8}$)\nllabel{ln:flow-splice-l}\;
  }
  \For{$\phi \gets 8$ \KwTo $7+R$}{
  $p_\phi\gets$Splice($p_{\phi-8},\,U^{\rightarrow(i)}_{\phi-8}$)\nllabel{ln:flow-splice-r}\;
  }
  \tcp{update all live rows}
  \For{$s \gets -R$ \KwTo $R$}{
  $c\gets K[i \bmod 8][s]$\nllabel{ln:flow-coef}\;
  \For{$t \gets 0$ \KwTo $7$}{
  $Z_t\gets$FMOPA($Z_t,\,c,\,p_{t+s}$)\;
  }
  }
  \tcp{retire the mature row}
  $m\gets i-R$;\ \ $a\gets m \bmod 8$\nllabel{ln:flow-mature}\;
  \If{$m \ge 0$}{
  $(V^{(m)}_0,\dots,V^{(m)}_7)\gets$Store($Z_0[a],\dots,Z_7[a]$)\nllabel{ln:flow-store}\;
  }
  Zero($Z_0[a],\dots,Z_7[a]$)\nllabel{ln:flow-zero}\;
  }
  \caption{Rolling accumulation of one 2D strip ($2R+1\le 8$).
  $Z_t$: tile $t$; $Z_t[a]$: its row $a$; $p_\phi$: phase vector;
  $K$: coefficient table.}
  \label{alg:flow-rolling}
\end{algorithm}

In the schedule above, an output is stored only after the last input row
in its range, and its slot is cleared only after the store.
The stored rows precede the physical-boundary correction.
Because the scan starts $R$ rows above the strip and ends $R$ rows below
it, the first and last target rows mature inside the loop without separate
startup or drain code.
Writing and clearing need not happen at the same scan position.
In 1D, we split the grid into contiguous segments and scan them in
parallel. Each vector lane reads the same local position in a different
segment. This interleaving lets a single outer product update several
segments at once. We write back each completed row without
disturbing the partial sums that are still accumulating in the other
rows of the tile.

Within each segment, the scan can write results in place.
At position $q$, it distributes the weighted contributions of input $q$
to all dependent outputs in that segment.
When output $q$ matures at $x=q+R$, the scan has moved past $q$
and can safely overwrite it.
At a segment boundary, however, the next segment can overwrite its
first inputs before the preceding segment reaches them.
We therefore save the boundary values before each pass and use these
copies for reads across segments.

In 3D, a row may leave ZA before it is complete.
The seven-point kernel accumulates five of the seven terms in ZA and adds
the two $x$ neighbors with vector multiply-accumulate after read-out,
before the row is stored and its slot zeroed.

\subsection{Outer-Product-Aligned Layout}
\label{sec:flow-layout}

Rolling accumulation fixes the tile rows as output slots, so the operand
supply depends on what the tile columns hold.
In every outer product of FlowStencil, the coefficient vector $\mathbf{c}$ runs
over the tile rows and the input vector $\mathbf{p}$ over the tile columns
(Sec.~\ref{sec:bg-stencil-sme}).
Lane $b$ of $\mathbf{p}$ must therefore hold the input that the output in
column $b$ needs at the current offset.
In the natural row-major layout, these inputs are shifted by the offset and
must be assembled from unaligned loads or register permutations
(Sec.~\ref{sec:bg-mapping}).
To remove this assembly, we introduce an outer-product-aligned layout, which stores the
grid so that most of these vectors become aligned loads.

In 2D, this layout is the \emph{phase layout}.
Within a 64-column strip, column $q$ belongs to phase $q \bmod 8$, and the
eight columns of phase $\phi$ are stored contiguously as
$U_\phi=[u_\phi,u_{\phi+8},\ldots,u_{\phi+56}]$.
Tile $t$ holds the outputs of phase $t$, so lane $b$ of the tile is strip
column $8b+t$.
At column offset $s$, these outputs need columns $8b+t+s$, which form the
phase vector $U_{t+s}$ whenever $0\le t+s\le 7$.
A horizontal offset therefore selects another stored vector instead of
building a shifted one.
Only the pairs with $t+s<0$ or $t+s>7$ cross the strip edge.
Algorithm~\ref{alg:flow-rolling} prepares their operands
$p_{-R},\dots,p_{-1}$ and $p_8,\dots,p_{7+R}$ once per input row
(lines~\ref{ln:flow-splice-l} and~\ref{ln:flow-splice-r}).

Splice combines values from the current strip and its neighbor.
For example, when $t=7$ and $s=1$, the required columns are
$8,16,\ldots,64$. The first seven come from phase zero of the current
strip and the last from phase zero of the next strip. At a physical
boundary, the halo supplies the missing value.
With $R=3$, these splices cost six vectors per input row and serve 12 of
the 56 outer products, and the other 44 read stored phase vectors directly.
The conversion is an in-place $8\times8$ transpose per row and strip,
which is its own inverse.
A call applies it once at entry and once at exit, and
line~\ref{ln:flow-store} of Algorithm~\ref{alg:flow-rolling} stores rows
directly in the phase layout.

\begin{figure}[!t]
  \centering
  \includegraphics[width=\columnwidth]{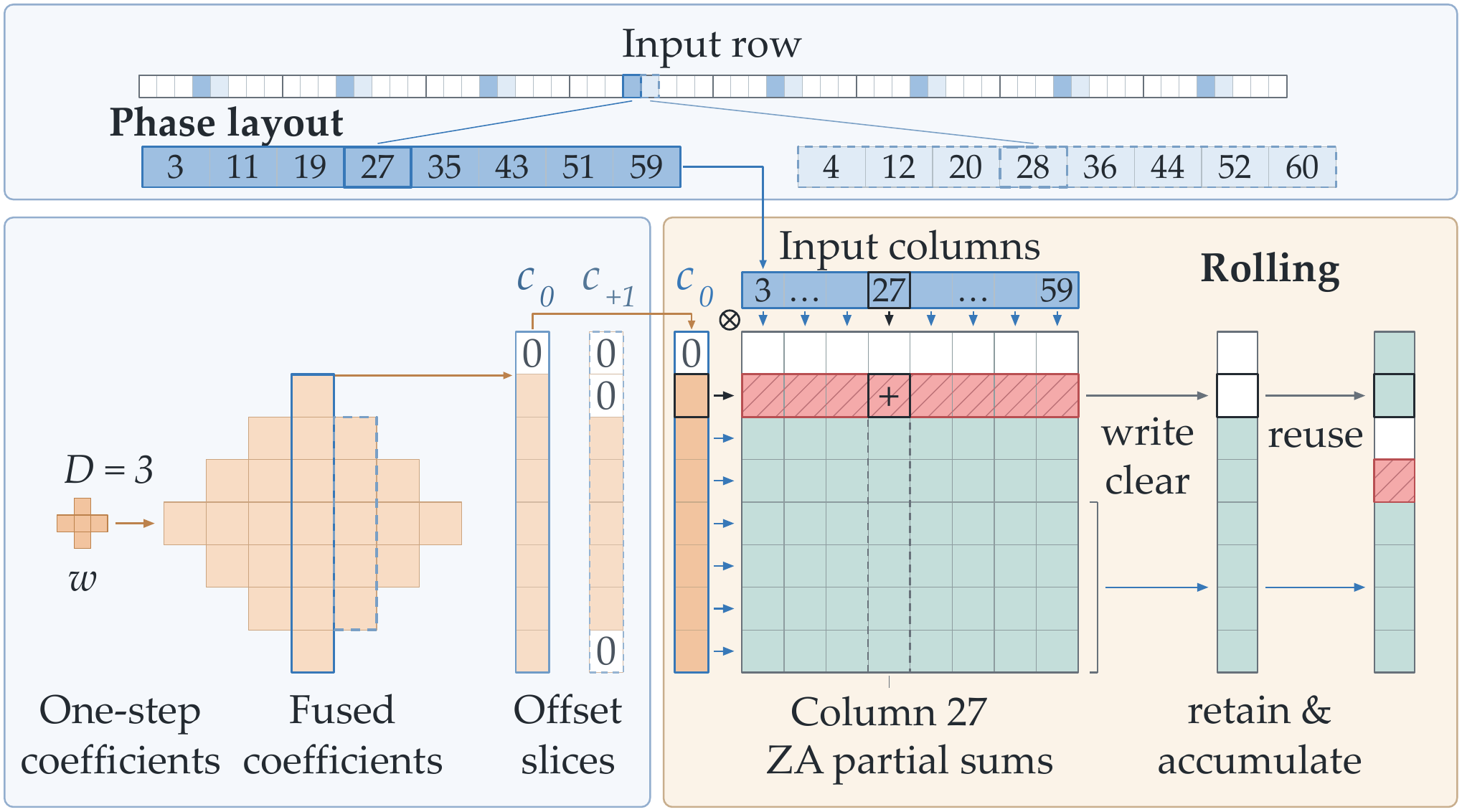}
  \caption{Phase layout and rolling accumulation in 2D FlowStencil ($D=3$).
    The $s=0$ update completes the hatched row.
    Green cells hold partial sums; white cells are empty.
    Narrow strips track row-slot reuse.}
  \label{fig:flow-layout}
\end{figure}

Fig.~\ref{fig:flow-layout} illustrates this supply for the 2D 25-point
stencil, i.e., the five-point stencil fused over $D=3$ steps.
At offsets $s=0$ and $s=+1$, tile 3 selects $U_3$ and $U_4$, respectively,
and the coefficient columns $\mathbf{c}_s=K[i\bmod8][s]$ have seven and
five nonzero entries.
The ring snapshots show the reuse of rolling accumulation.
Mature rows are written and cleared, while other slots retain their
partial sums for subsequent updates.

\subsection{Time-Step Fusion and Pipelining}
\label{sec:flow-time}

\subsubsection{Algebraic Temporal Fusion}
\label{sec:flow-fusion}

\begin{figure}[!t]
  \centering
  \includegraphics[width=\columnwidth]{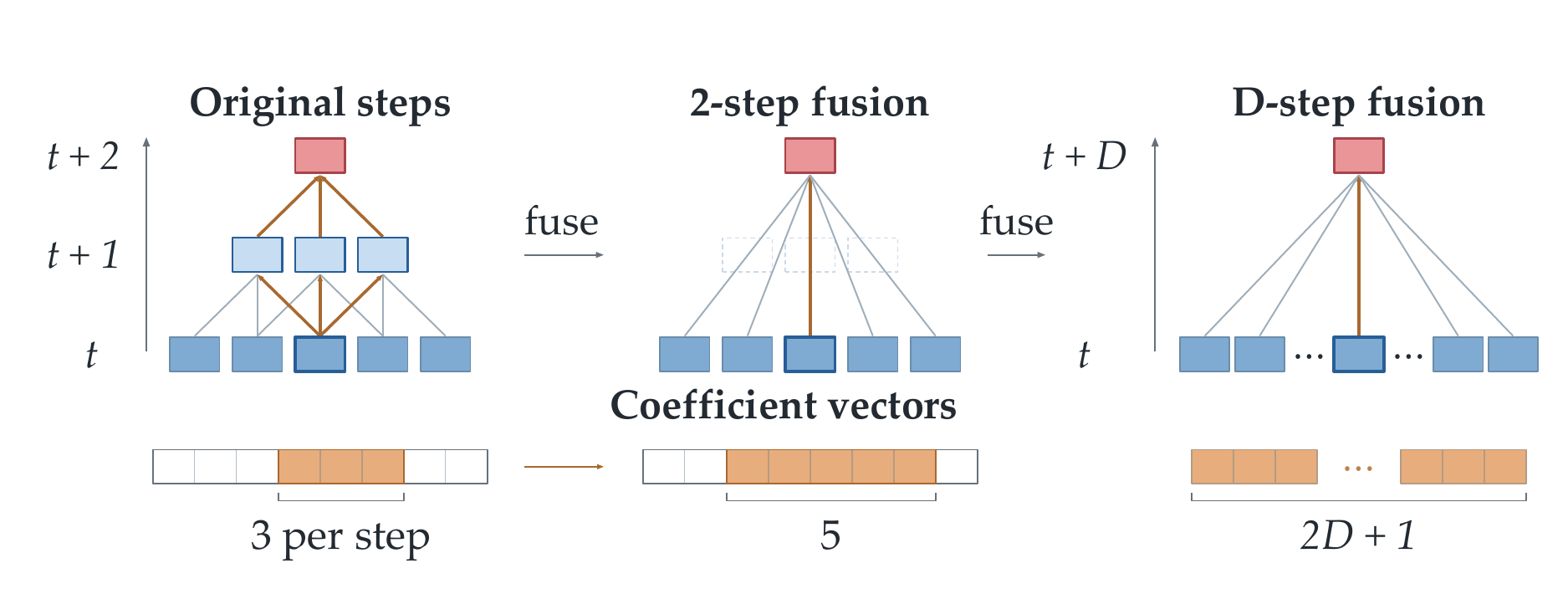}
  {
    \caption{Algebraic temporal fusion of a 1D three-point stencil.
      Dashed boxes mark eliminated intermediate values.
      Orange entries are nonzero; white slots are zero.
      Fusion over $D$ steps gives $2D+1$ coefficients.}
    \label{fig:flow-temporal-fusion}}
\end{figure}

Algebraic temporal fusion advances a stencil by several time steps within
one rolling scan, so the intermediate time levels need not be written to
memory.
The update in Eq.~(\ref{eq:stencil}) is linear with the same weights at
every interior point and step, so substituting it into itself $D$ times
expresses $u^{t+D}$ directly in terms of $u^{t}$.
The fused weights are the $D$-fold self-convolution of $w$, and the fused
update has effective radius $R=rD$.
Rolling accumulation scans it like a single step, and the intermediate
levels $t+1$ through $t+D-1$ are never formed for interior points.
Fusion reorders the floating-point additions, so the results match the
step-by-step computation up to rounding.
{Fig.~\ref{fig:flow-temporal-fusion} illustrates how algebraic
  composition removes intermediate values and widens the coefficient support
  for a one-dimensional three-point stencil.}

In 1D, fusion is what makes matrix execution useful.
A three-point stencil,
$u^{t+1}_i = w_L u^{t}_{i-1} + w_C u^{t}_i + w_R u^{t}_{i+1}$,
sends each input to only three outputs per step, so most coefficients of
an $8\times8$ outer product would be zero.
Fusing $D$ steps gives
\begin{equation}
  u^{t+D}_i = \sum_{h=0}^{2D} g_h\, u^{t}_{i-D+h},
  \label{eq:1d-fusion}
\end{equation}
where $g_h$ is the coefficient of $z^h$ in $(w_L + w_C z + w_R z^2)^D$,
{so each input contributes to $2D+1$ outputs, improving outer-product utilization}.
A radius-$r$ stencil fuses in the same way to radius $rD$.

A 1D call with $T$ steps executes $\lfloor T/D\rfloor$ fused passes.
The remaining $T \bmod D$ steps run as single steps.
Equation~(\ref{eq:1d-fusion}) assumes that every intermediate value
comes from a stencil update. A fixed endpoint instead retains its
prescribed value. For outputs that depend on such an endpoint, we
apply the original steps locally, starting from the input to the fused
pass and holding the endpoint fixed at every step.

The 2D instantiation fuses the same way with $R=D\le3$, which keeps
$2R+1\le8$ in Algorithm~\ref{alg:flow-rolling}, and after each fused sweep
it recomputes a band of $D-1$ points along each edge with original steps
before the buffers swap.

\subsubsection{Temporal Pipeline}
\label{sec:flow-pipeline}

\begin{algorithm}[!t]
  \SetKw{KwStep}{step}
  \For{$t \gets 0$ \KwTo $T-3$ \KwStep $3$}{
    \ForEach{$y$ strip}{
      \For{$z \gets -2$ \KwTo $Z$ \KwStep $2$\nllabel{ln:pipe-z}}{
        \For{$k \gets 1$ \KwTo $3$}{
          $s\gets z+2-k$\nllabel{ln:pipe-lag}\;
          \eIf{UseSME($k$) \textbf{and} $0\le s<Z-1$}{
            PairSME($k,s$)\nllabel{ln:pipe-sme}\;
          }{
            \For{$p \gets s$ \KwTo $s+1$}{
              Plane($k,p$)\nllabel{ln:pipe-plane}\;
            }
          }
        }
      }
    }
    Swap($B_0,B_3$)\;
  }
  \lFor{$j \gets 1$ \KwTo $T \bmod 3$}{SingleStep($B_0$)}
  \caption{Temporal pipeline of a 3D grid.
    $B_0$, $B_3$: global grids; $B_1$, $B_2$: four-plane ring buffers;
    stage $k$ writes $B_k$.}
  \label{alg:flow-pipeline}
\end{algorithm}

Applied to a 3D stencil, algebraic temporal fusion would widen the
dependence range in all three directions.
The partial sums and the strip halo would grow with $D$, and the boundary
correction would apply to six faces.
For 3D, FlowStencil therefore advances multiple time steps with a temporal
pipeline.
The pipeline keeps the original stencil at every stage and moves the reuse
across time steps from ZA to cache-resident buffers, so the intermediate
levels make no round trips through the global grids.

Algorithm~\ref{alg:flow-pipeline} gives the schedule.
Each of its three stages computes one original time step, and stage~$k$
writes level $t+k$ into $B_k$, where $B_1$ and $B_2$ are four-plane ring
buffers of one strip, so only the first and last stages touch the global
grids $B_0$ and $B_3$.
PairSME($k,s$) is a dual-plane SME kernel that computes planes $s$ and
$s+1$ together from four source planes, so the two inner planes feed both
outputs.

UseSME($k$) lets the pipeline combine SME and SVE stages.
An SME stage processes two planes together whenever both are valid.
For SVE stages and incomplete pairs, Plane computes each valid plane
separately. Both paths read $B_{k-1}$ and write $B_k$.
Stage $k$ trails stage $k-1$ by one plane (line~\ref{ln:pipe-lag}), so a
buffer plane is overwritten only after its last read.
The halo shrinks by one row per stage, so strips never exchange
intermediate values, and stages~1 and~2 copy the fixed physical boundary
into their buffers.
The rounds at line~\ref{ln:pipe-z} extend past both ends of the grid and
thus fill and drain the buffers without separate code.
Table~\ref{tab:flow-instances} summarizes the mechanisms of each
instantiation.

\begin{table}[t]
  \centering
  \caption{Mechanisms of the FlowStencil instantiations.}
  \label{tab:flow-instances}
  \footnotesize
  \setlength{\tabcolsep}{3pt}
  \begin{tabular}{@{}lp{0.27\columnwidth}p{0.25\columnwidth}p{0.32\columnwidth}@{}}
    \toprule
       & Operand supply                                                       & Output state & Time stepping\tabularnewline
    \midrule
    1D & \raggedright Segment interleaving
       & \raggedright In-place writeback
       & \raggedright Algebraic temporal fusion\tabularnewline
    2D & \raggedright Phase layout
       & \raggedright Row-slot ring
       & \raggedright Single step or algebraic temporal fusion\tabularnewline
    3D & \raggedright Dual-plane kernel
       & \raggedright ZA rows; buffer planes
       & \raggedright Temporal pipeline\tabularnewline
    \bottomrule
  \end{tabular}
\end{table}

\subsection{Implementation Optimizations}
\label{sec:flow-opt}

To further improve performance and reduce instruction overhead, we adopt
several implementation optimizations that remove preparation work from the
inner loops and organize memory accesses.
Precomputed coefficient tables move coefficient construction out of the
scan, so each update only loads its coefficient vector.
We handle edge strips separately so that interior updates need no
boundary checks.
Aligned rows and padded strides avoid split loads and cache conflicts,
while software prefetching hides the latency of input rows and column
stores. In 3D, we size each strip so that intermediate planes remain
in cache until the next stage consumes them.

\section{Evaluation}
\subsection{Experimental Setup}
\label{sec:eval-setup}

\textbf{Platform.}
We evaluate FlowStencil on a dual-socket Arm server.
Each core supports 512-bit SVE and SME, with private 32\,KiB L1 data and
768\,KiB L2 caches.
Single-core runs are pinned to one core {at approximately 2.0\,GHz},
with memory bound to its local NUMA node.
All methods request 2\,MiB transparent huge pages for large arrays;
we verify huge-page coverage and memory placement.

\begin{figure}[!t]
  \centering
  \includegraphics[width=\columnwidth]{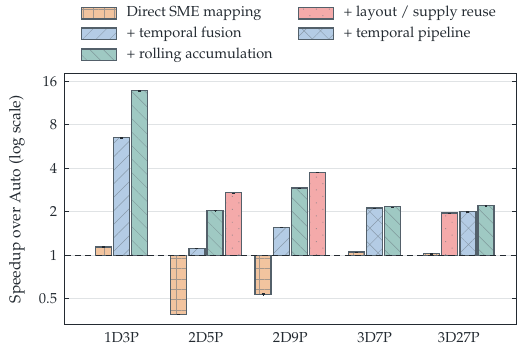}
  \caption{Cumulative single-core ablation of FlowStencil. Bars show the median
  of three paired speedups; whiskers show min--max.}
\label{fig:flow-ablation}
\end{figure}

\begin{figure*}[!t]
  \centering
  \includegraphics[width=\textwidth]{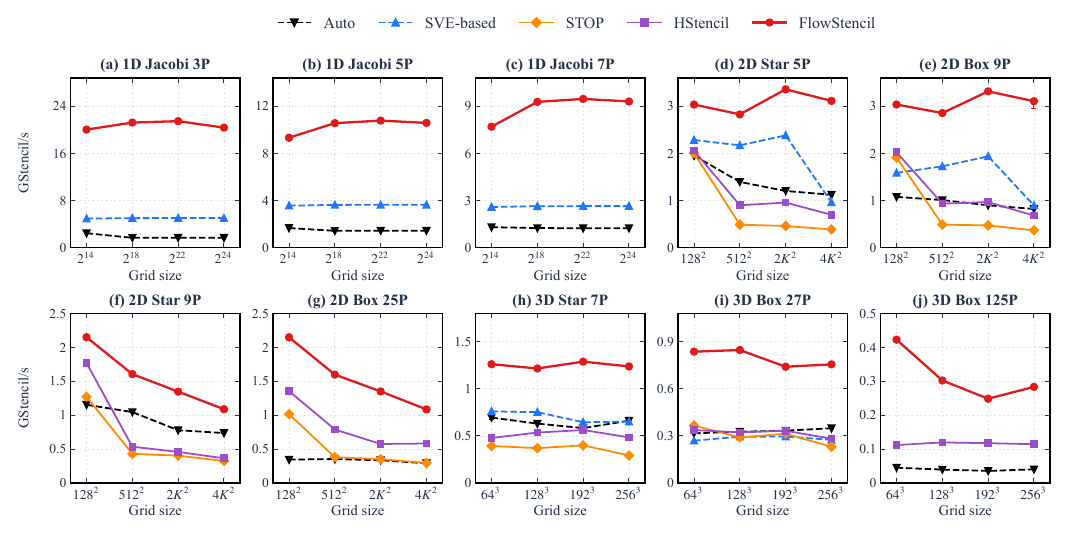}
  \caption{Single-core throughput of {ten} stencils. Points show three-run
    medians; whiskers show min--max.}
  \label{fig:formal-performance}
\end{figure*}

\textbf{Protocol.}
All stencils use double-precision floating-point arithmetic (FP64).
We use a Clang 19.1.7-based compiler with
{processor-specific tuning, }\texttt{-O3}{, and }
\texttt{-msve-vector-bits=512}.
Every call is checked pointwise against a scalar step-by-step reference,
requiring $|u-u_{\mathrm{ref}}| \le
  10^{-11}(1+|u_{\mathrm{ref}}|)$.
Timing covers the complete method call, including internal allocation and
layout conversion; external input initialization and reference checking
are excluded.
For Fig.~\ref{fig:flow-ablation} and Fig.~\ref{fig:formal-performance}, each
configuration receives one warm-up and three timed repetitions, with
every call in a fresh process and method order rotated.
The multicore protocol is specified in Section~\ref{sec:eval-multicore}.

We report throughput in GStencil/s, where one stencil update advances
one interior grid point by one original time step and G denotes $10^9$.
Fused and pipelined implementations count all original time steps completed.
Throughput is the three-run median, with min--max error bars.
Single-core speedups are medians of the three same-round
baseline-to-FlowStencil time ratios.
Ablation bars use the corresponding Auto-to-variant time ratios;
incremental gains are ratios of the unrounded bar medians.

\textbf{Benchmark set.}
Table~\ref{tab:eval-benchmarks} lists {ten} Jacobi stencils with asymmetric
coefficients and fixed boundaries.
Stencil names indicate dimensionality and point count; Star and Box
denote the neighborhood shape.
$N$ is the interior grid size per dimension, and $T$ is the number of
original time steps. $D$ denotes algebraic temporal-fusion depth.
We decrease $T$ as the grid grows to keep the work near $3.2\times10^9$
original point updates per single-core configuration.
Each $T$ is a multiple of the corresponding fusion depth or pipeline length.

\begin{table}[t]
  \centering
  \caption{Single-core benchmark sizes and FlowStencil configurations.}
  \label{tab:eval-benchmarks}
  \footnotesize
  \setlength{\tabcolsep}{2pt}
  \renewcommand{\arraystretch}{1.1}
  \begin{tabular*}{\columnwidth}{@{}l@{\extracolsep{\fill}}cll@{}}
    \toprule
    Stencil & $r$ & $N$ & FlowStencil configuration \\
    \midrule
    1D3P & 1 & $2^{14},2^{18},2^{22},2^{24}$ & In-place, $D=16$ \\
    1D5P & 2 & $2^{14},2^{18},2^{22},2^{24}$ & In-place, $D=8$ \\
    1D7P & 3 & $2^{14},2^{18},2^{22},2^{24}$ & In-place, $D=8$ \\
    2D5P & 1 & $128,512,2048,4096$ & Phase, $D=3$\textsuperscript{a} \\
    2D9P & 1 & $128,512,2048,4096$ & Phase, $D=3$\textsuperscript{a} \\
    2D Star9P & 2 & $128,512,2048,4096$ & Phase, single step \\
    {2D Box25P} & {2} & {$128,512,2048,4096$} & {Phase, single step} \\
    3D7P & 1 & $64,128,192,256$ & 3-stage pipeline \\
    3D27P & 1 & $64,128,192,256$ & 3-stage pipeline \\
    3D Box125P & 2 & $64,128,192,256$ & Phase, single step \\
    \bottomrule
  \end{tabular*}
  \par\vspace{2pt}
  \begin{minipage}{\columnwidth}
    \scriptsize\raggedright
    $r$: original stencil radius. In-place: in-place rolling fusion.
    \textsuperscript{a}$D=1$ at $N=128$.\newline
    $T$ follows the listed order of $N$: 1D/2D:
    $196608,12288,768,192$; 3D: $12288,1536,456,192$.
  \end{minipage}
\end{table}

\textbf{Compared methods.}
The single-core Auto baseline uses compiler-vectorized two-buffer loops.
We also compare with an SVE-based implementation, as well as
HStencil~\cite{Huang+:sc25hstencil} and STOP~\cite{Zhao+:ics24vopstencil}.
Given the implementation complexity of SVE for multidimensional stencils
with larger radii, we do not extend this baseline to 2D Star9P{, 2D Box25P,} or
3D Box125P.
The 2D HStencil implementations are ports of the corresponding public
kernels. Its radius-one 3D implementations adapt a public higher-radius
organization; its 125-point box kernel is adapted to the benchmark
coefficients. STOP is implemented from its published algorithm.
All methods for a stencil use identical initial grids and boundary
conditions, with matching coefficients.
Each panel includes the available implementations measured on that task.
The multicore Auto and SVE baselines use their respective blocked
implementations, which differ from the single-core entries.

\textbf{Run-to-run dispersion.}
We measure dispersion as $(t_{\max}-t_{\min})/\bar{t}$ over the three timed
repetitions.
Across the {160} method--configuration pairs in Fig.~\ref{fig:formal-performance},
its median is {0.28}\%; {146} pairs are below 2\%, and the maximum is {8.51}\%.

\subsection{Ablation Analysis}
\label{sec:eval-breakdown}

Table~\ref{tab:flow-1d3p-static-cost} illustrates the execution-cost
reductions from temporal fusion and in-place rolling in 1D3P.
Fusion reduces repeated grid accesses and computation; rolling further
eliminates input rereads between blocks at the same outer-product count.

Fig.~\ref{fig:flow-ablation} starts from direct SME mappings with fixed
output blocks and cumulatively adds FlowStencil's designs.
The 1D starting point is an unfused mapping control constructed for this
study.
Each bar measures the complete-call speedup over Auto; each increment
depends on the preceding implementation and the order of additions.
The y-axis is logarithmic, and the dashed line marks Auto.
The ablation follows the single-core protocol in
Section~\ref{sec:eval-setup}, using the third size listed for each
corresponding stencil in Table~\ref{tab:eval-benchmarks}.

Direct outer-product mapping gives limited gains: the natural-layout 2D
kernels reach 0.39--0.53$\times$ Auto's throughput, while the 1D and 3D
kernels reach 1.02--1.14$\times$.
The mapping itself does not reduce grid reads and writes at each time step.
FlowStencil advances multiple original time steps per traversal to amortize
these repeated scans.
With output blocks still fixed, algebraic temporal fusion accelerates
the single-step kernel by 5.72$\times$ on 1D3P at $D=16$.
At $D=3$, it accelerates 2D5P and 2D9P by 2.86$\times$ and
2.92$\times$, respectively.
The 3D7P pipeline is 2.02$\times$ faster than its single-step kernel,
passing local intermediate planes between stages without materializing
full intermediate grids.

Rolling accumulation complements temporal fusion by removing the input
rereads that increase with fusion depth.
In Fig.~\ref{fig:flow-ablation}, in-place rolling gives a further
2.11$\times$ speedup on fused 1D3P.
On the tested 2D grids, rolling leaves single-step performance essentially
unchanged but accelerates the fused $D=3$ versions by 1.83$\times$ and
1.87$\times$ on 2D5P and 2D9P, respectively.
Fusion increases the input overlap between adjacent fixed blocks;
rolling reuses each loaded input across the live partial sums.
Increasing $D$ from two to three lowers the fixed-block speedup over
Auto by 6--15\%, but raises the rolling speedup by 32--33\%.
At these configurations, rolling turns deeper fusion from a slowdown
into a gain.
Within the 3D pipelines, rolling carries partial sums across block
boundaries and adds 2\% on 3D7P and 10\% on 3D27P.

\begin{table}[t]
  \centering
  \caption{1D3P costs per 1,024 original point updates along the ablation chain.}
  \label{tab:flow-1d3p-static-cost}
  \begingroup
  \setlength{\tabcolsep}{1.5pt}
  \renewcommand{\arraystretch}{1.1}
  \footnotesize
  \begin{tabular*}{\linewidth}{@{\extracolsep{\fill}}lrrrrrrr@{}}
    \toprule
    & \multicolumn{5}{c}{Steady-state counts} & \multicolumn{2}{c}{Measured} \\
    \cmidrule(lr){2-6}\cmidrule(l){7-8}
    Version & \shortstack{Grid\\loads} & \shortstack{Grid\\stores}
    & \shortstack{MUL/\\FMA} & FMOPA & \shortstack{ZA\\clears}
    & \shortstack{Retired\\inst.} & \shortstack{User\\cycles} \\
    \midrule
    Auto & 384 & 128 & 384 & 0 & 0 & 1,408.0 & 1,243.1 \\
    \shortstack[l]{Direct SME\\mapping} & 160 & 128 & 0 & 160 & 16 & 1,762.6 & 1,113.4 \\
    + Fusion & 40 & 8 & 0 & 40 & 1 & 292.6 & 239.5 \\
    \textbf{+ Rolling} & 8 & 8 & 0 & 40 & 1 & 100.8 & 95.5 \\
    \bottomrule
  \end{tabular*}
  \par\vspace{3pt}
  \begin{minipage}{\linewidth}
    \scriptsize
    Static counts cover steady-state grid operations, excluding coefficient
    accesses and setup or boundary work. Vectors hold 8 FP64 values;
    FMOPA accumulates an $8\times8$ outer product into ZA.
    Measured counts are user-mode medians of three complete calls at
    $N=2^{24}$, $T=192$.
    Direct SME mapping: $D=1$; both subsequent versions: $D=16$.
    + Rolling is FlowStencil with in-place rolling accumulation.
  \end{minipage}
  \endgroup
\end{table}

FlowStencil also improves operand supply.
In Fig.~\ref{fig:flow-ablation}, supply reuse accelerates the 3D27P
single-step kernel by 1.91$\times$; the temporal pipeline then adds
about 2\%.
For the fused rolling 2D kernels, the phase layout with row alignment
and input prefetching gives a further 1.33$\times$ on 2D5P and
1.28$\times$ on 2D9P.

\subsection{Single-Core Performance}
\label{sec:eval-single}

Fig.~\ref{fig:formal-performance} compares single-core throughput for
{ten} stencils.
The four grid sizes are equally spaced on the x-axis ($K=1024$),
with independent y-axis ranges; time-step counts are given in
Table~\ref{tab:eval-benchmarks}.
FlowStencil is fastest in all {40} configurations, with a geometric mean speedup
of $\FlowStencilGeoMeanBestSpeedup\times$ and a maximum of $\FlowStencilMaxBestSpeedup\times$ over the fastest available
baseline in each configuration.

Panels~(a)--(c) of Fig.~\ref{fig:formal-performance} show that FlowStencil
maintains broadly flat throughput across the four 1D sizes.
Fusion advances 16 time steps per sweep for 1D3P, with an eight-step
depth for the radius-two and radius-three stencils, amortizing grid
traversal across time steps.
FlowStencil leads the SVE-based baseline by 2.62--4.29$\times$; the other
compared SME implementations do not cover these 1D stencils.
Across all 1D configurations, FlowStencil achieves at least 5.64$\times$ the
throughput of Auto, reaching $\FlowStencilMaxAutoSpeedup\times$ on 1D3P.

Panels~(d) and (e) of Fig.~\ref{fig:formal-performance} show that HStencil
and STOP lose throughput as the 2D grid outgrows L2.
Their fixed-block kernels exploit spatial reuse but sweep the full grid
at every time step, limiting reuse between steps once the grid no longer
remains cached.
HStencil's spatial prefetching improves data delivery without reducing
this sweep frequency.
At $128^2$, both buffers fit in L2 and FlowStencil leads HStencil by
1.48--1.50$\times$.
From $512^2$ onward, each buffer exceeds L2, and HStencil and STOP retain
19--48\% of their small-grid throughput, while FlowStencil retains 93--111\%.
FlowStencil switches from one step per sweep at $128^2$ to three steps per fused
full-grid sweep, extending its lead to 3.06--4.59$\times$ over HStencil
and 5.83--8.52$\times$ over STOP.

The FlowStencil curves in panels~(d) and (e) of Fig.~\ref{fig:formal-performance}
nearly overlap in point-update throughput.
FlowStencil leads Auto by 1.55--2.80$\times$ on 2D5P and 2.82--3.79$\times$
on 2D9P.
Vector baselines perform arithmetic for each neighbor term; FlowStencil uses
a common outer-product organization whose cost depends less on the
number of nonzero coefficients.
The box stencil therefore benefits more from this organization.
{Input reuse through the phase layout and rolling accumulation also
applies to the radius-two 2D Star9P and 2D Box25P stencils.
Their single-step implementations achieve speedups of 1.22--1.76$\times$
and 1.59--2.34$\times$, respectively, over the best available baseline
at each size (Fig.~\ref{fig:formal-performance}(f,g)).}

For 3D7P and 3D27P, whose full grids all exceed L2, FlowStencil's three-stage
temporal pipeline passes local intermediate planes through L2-resident
ring buffers.
It advances three time steps per pass, reducing reads and writes of full
intermediate grids.
3D7P benefits primarily from this temporal reuse; on 3D27P, the larger
increment comes from supply reuse, reflecting the value of efficient
operand delivery for a dense neighborhood
(Section~\ref{sec:eval-breakdown}).
With these forms of reuse, FlowStencil is 1.62--2.59$\times$ faster than the
best available baseline at each size in panels~{(h) and (i)} of
Fig.~\ref{fig:formal-performance}.

For the 125-point 3D Box125P neighborhood, the phase layout reuses input
vectors across horizontal offsets, while rolling accumulation distributes
their contributions to multiple outputs.
Together with input-plane prefetching and bands sized for the cache,
the single-step implementation is {2.12--3.78}$\times$ faster than
HStencil, the fastest available baseline
(Fig.~\ref{fig:formal-performance}{(j)}).
Spatial reuse thus also benefits this higher-radius computation without
temporal fusion.

\subsection{Multicore Scalability}
\label{sec:eval-multicore}

\begin{figure*}[!t]
  \centering
  \includegraphics[width=\textwidth]{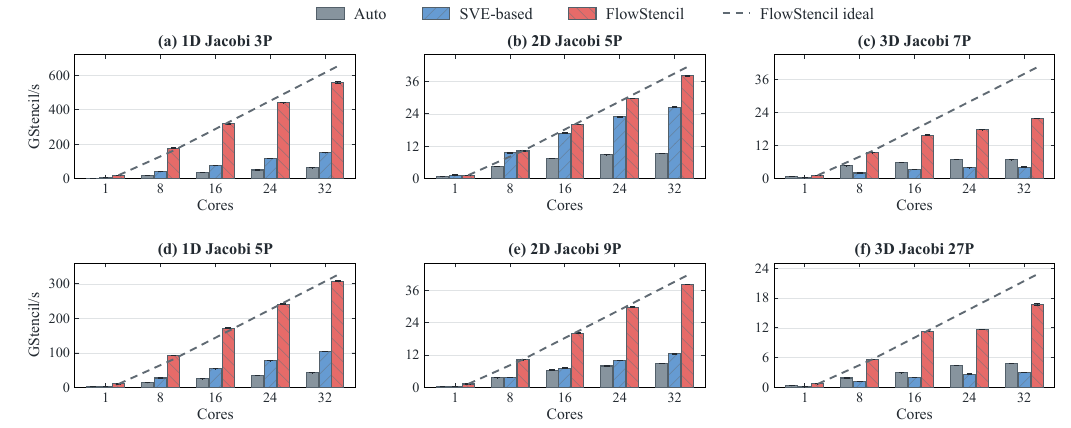}
  \caption{\protect\rev{Multicore throughput.} Grids: $2^{24}$ (1D),
    $4096^2$ (2D), $256^3$ (3D); $T=1024$ (1D/2D), $256$ (3D).
    Bars show three-run medians with min--max whiskers.
    {Dashed lines show ideal linear scaling from FlowStencil's one-core throughput.}}
  \label{fig:flow-multicore-scaling}
\end{figure*}

Fig.~\ref{fig:flow-multicore-scaling} compares strong scaling of six
stencils from one to 32 cores within one NUMA node, with one worker per
core. Auto uses tessellating time--space tiles~\cite{Yuan+:sc17}, while
the SVE-based baseline uses a blocked multicore implementation.
We follow the protocol in Section~\ref{sec:eval-setup}, except that
worker teams are prestarted outside the timed region and no full-stencil
warm-up is performed. Cross-method speedups are ratios of median
throughputs; scaling is normalized to the one-core result of the same
multicore implementation.

At 32 cores, FlowStencil leads on all six stencils, reaching 17.2--30.1$\times$
its one-core throughput. Its advantages over Auto and the SVE-based
baseline are 3.16--8.74$\times$ and 1.44--5.44$\times$, respectively.

FlowStencil assigns cache-resident tiles to cores in 1D and 2D, and its lead
over Auto grows from one to 32 cores. Both 2D stencils scale nearly
linearly, reaching about 92\% parallel efficiency at 32 cores while
maintaining similar point-update throughputs, consistent with the
single-core results in Fig.~\ref{fig:formal-performance}.

In 3D, FlowStencil partitions the temporal pipeline along $z$ to balance tasks,
with additional recomputation of dependency planes at segment boundaries.
Despite its low arithmetic intensity, 3D7P reaches 17.23$\times$ its
one-core throughput at 32 cores; 3D27P reaches 23.61$\times$.
In complete calls including these overheads, both pipelines remain
5.14--5.44$\times$ faster than the SVE-based baseline.

\section{Related Work}
\label{sec:related-work}

\emph{Space--time reuse.} Spatial and temporal blocking reduce traffic by keeping
dependent regions close to the processor. Time skewing and stencil tessellation
reshape the iteration space to expose reuse~\cite{Wonnacott:ijpp02,Bondhugula+:pldi08,Yuan+:sc17,Wonnacott:ipdps00,Jin+:sc01,Frigo.Strumpen:ics05,Strzodka+:ics10,Strzodka+:icpp11}.
Polyhedral and wavefront variants extend reuse to multicore and GPU sweeps
~\cite{Nguyen+:sc10,Wellein+:COMPSAC09,Yount.Duran:pmbs16,Malas+:siamjosc15,Grosser+:cgo14}.
Compiler-directed higher-order transformations and semi-stencil layouts target larger
neighborhoods~\cite{Basu+:ipdps15,Cruz.Araya-polo:toms14}, while cache-capacity
and tiling analyses quantify when reuse fits the memory hierarchy
~\cite{Leopold:ipdps02,Frumkin.Wijngaart:jacm02}.
Temporal Vectorization packs points from multiple time steps into SIMD registers,
while Jigsaw addresses lane conflicts and temporal merging
~\cite{Yuan+:sc21tv,Zhang+:ppopp25jigsaw,Henretty+:ics13,Henretty+:cc11,Sedaghati+:pact11,Yount:hpcc15,Zumbusch:para12,Jumah.Kunkel:wpmvp19}.
Compiler work addresses data permutations and alignment constraints
~\cite{Ren+:pldi06,Eichenberger+:pldi04,Wu+:cgo05}.
Other studies organize SIMD across loops and interleaved data, while compiler
evaluations compare the resulting vectorization strategies
~\cite{Nuzman+:pldi06,Nuzman.Zaks:pact08,Zhou.Xue:cgo16,Zhou.Xue:taco16,Maleki+:pact11}.
Stencil code-generation frameworks expose these choices through reusable kernels
and autotuning~\cite{Yount+:wolfhpc16,Christen+:ipdps11}.
Revisiting Temporal Blocking shows that fusion depth is bounded by dependence growth.
On-chip capacity and redundant work impose additional limits~\cite{Zhang+:ics23ebisu}.
These methods organize cache tiles or SIMD registers. FlowStencil transfers the same locality
objective to SME, where incomplete outputs in ZA become the state that advances through
the grid while the next outer product is supplied.

\emph{Matrix-oriented mappings.} STOP rewrites stencils in scatter form and organizes
coefficient lines around a fixed output block for outer-product execution~\cite{Zhao+:ics24vopstencil}.
HStencil combines outer products with vector multiply-accumulate operations, in-place
partial sums, and interleaved scheduling~\cite{Huang+:sc25hstencil}. SMEStencil maps
axis-aligned one-dimensional operators into high-order three-dimensional stencils,
with memory reorganization and multicore execution~\cite{Wang+:tpds26smestencil}.
LoRAStencil follows a GPU tensor-core path and uses low-rank structure to reduce
shared-memory traffic in box stencils. Structured-sparsity and strided-swapping
systems further adapt sparse stencil matrices to tensor-core execution
~\cite{Zhang+:sc24lorastencil,Li+:sc25sparstencil,Gu+:ppopp26spider}. These mappings
target different hardware and execution grains. A standalone one-dimensional stencil
is a complete time-evolving grid, whereas SMEStencil's one-dimensional operators are
axis components of a higher-dimensional computation. FlowStencil uses rolling accumulation
to couple output maturity with operand layout and reuse across both cases.

\emph{Application-level organization.} Atmospheric stencil applications have been
optimized by coupling leap-format finite-difference updates with three-dimensional
decomposition and shifting communication~\cite{Cao+:ipdps20agcm,Cao+:tpds23agcm}.
Bioinformatics offers a related regular-dependence workload: CUDASW++4.0 tiles
Smith--Waterman alignment matrices and uses GPU wavefront execution to expose
parallel dynamic-programming updates~\cite{Schmidt+:bmc24cudasw}.
Composite-stencil frameworks additionally optimize graph-level fusion together with
kernel generation~\cite{Liu+:sc24moirae}.
FlowStencil complements these application-level approaches at the kernel level by connecting
outer-product supply to output lifetimes and time stepping on SME.

\section{Conclusion}
This paper presents FlowStencil, a rolling-accumulation scheme for Arm SME that
organizes stencil execution around output lifetimes.  It keeps live outputs in
ZA or cache-resident buffers until their contributions complete, then writes
results and recycles storage.  Outer-product-aligned layouts reduce operand
reorganization.  Algebraic temporal fusion and temporal pipelining reduce
intermediate-grid traffic and keep reusable time levels close to the
computation.  On the evaluated Arm SME platform, FlowStencil reaches up to
$\FlowStencilMaxAutoSpeedup\times$ over an auto-vectorized
implementation and $\FlowStencilGeoMeanBestSpeedup\times$ on average
over state-of-the-art stencil implementations.
The tested multicore study shows positive throughput scaling across all six
kernels.

Future work will extend FlowStencil beyond Arm SME to other matrix and tensor
architectures, separating its output-lifetime abstraction from
architecture-specific register and layout mechanisms.  A compiler with a
hardware-aware cost model could automatically generate and tune
hardware-specific execution plans and optimized kernels.
Building on these architecture and compiler extensions, future work will study
distributed-memory execution with halo exchange and broader stencil operators
with variable coefficients or irregular boundaries.


\end{document}